\documentclass[acmsmall,screen,nonacm]{acmart}

\usepackage{amsmath}
\usepackage{multirow}
\usepackage{tabularx}
\input{src/define}
\usepackage{tcolorbox}
\tcbuselibrary{skins,breakable}
\newtcolorbox{rqanswer}[1]{
  enhanced,
  breakable,
  title={#1},
  colback=black!2,
  colframe=black!45,
  colbacktitle=black!8,
  coltitle=black,
  fonttitle=\bfseries,
  boxrule=.5pt,
  arc=1pt,
  left=4pt,
  right=4pt,
  top=3pt,
  bottom=3pt,
  before skip=7pt,
  after skip=7pt
}
\usepackage{makecell}
\usepackage{algorithm}
\usepackage{algpseudocode}
\usepackage{listings}
\usepackage{subcaption}
\usepackage{tikz}
\usetikzlibrary{arrows.meta,positioning,fit,calc}
\usepackage{colortbl}
\graphicspath{{figures/}}
\AtBeginDocument{%
  }

\setcopyright{none}
\begin{document}

\title[When Requirements Leave Choices Open]{When Requirements Leave Choices Open: How Coding Agents Ask, Assume, and Implement}

\author{Kunyi Li}
\orcid{0009-0006-7218-0989}
\affiliation{%
  \institution{Zhejiang University}
  \city{Hangzhou}
  \country{China}
}
\email{lkyzju@zju.edu.cn}

\author{Long Wang}
\authornote{Corresponding authors.}
\affiliation{%
  \institution{WeChat Pay, Tencent Inc}
  \city{Shenzhen}
  \state{Guangdong}
  \country{China}
}
\email{oliverlwang@tencent.com}

\author{Sai Wu}
\authornotemark[1]
\orcid{0000-0002-7903-1496}
\affiliation{%
  \institution{Zhejiang University}
  \city{Hangzhou}
  \country{China}
}
\email{wusai@zju.edu.cn}

\author{Fangwen Mu}
\affiliation{%
  \institution{WeChat Pay, Tencent Inc}
  \city{Shenzhen}
  \state{Guangdong}
  \country{China}
}
\email{fangwenmu@tencent.com}

\author{Xiu Tang}
\orcid{0000-0001-8611-0283}
\affiliation{%
  \institution{Zhejiang University}
  \city{Hangzhou}
  \country{China}
}
\email{tangxiu@zju.edu.cn}

\author{Jun Zhou}
\affiliation{%
  \institution{WeChat Pay, Tencent Inc}
  \city{Shenzhen}
  \state{Guangdong}
  \country{China}
}
\email{anderszhou@tencent.com}

\renewcommand{\shortauthors}{Li et al.}

\begin{abstract}
Requirement underspecification has long been studied in requirements engineering. This problem becomes more consequential as coding agents increasingly work as an automated requirement resolver. Prior work has established that clarification can improve coding outcomes under ambiguous requirements. Yet existing evaluations provide limited evidence about how agents handle individual unresolved behavioral choices, which we call stakeholder decisions: which decisions they raise for clarification, which they silently resolve, and what they ultimately implement. To bridge this gap, we conduct an empirical study that traces individual stakeholder decisions from clarification through implementation. Our study uses \ifbName{}, a controlled benchmark of \ifbNTasks{} feature-implementation tasks and \ifbNTargets{} stakeholder decisions across \ifbNRepos{} repositories. For each decision, the benchmark captures three aspects: whether the requirement exposes the unresolved behavioral facet, whether repository evidence uniquely resolves it, and how consequential an incorrect choice would be.

We study three models, \ifbModelGPT{}, \ifbModelDeepSeek{}, and \ifbModelGLM{}, in the same \ifbAgentHarness{} harness. Only \ifbModelGLM{} reaches a recovery rate of 61.7\% when the requirement names the unresolved facet but withholds its assignment; every other model--visibility setting remains below 40\%. Agents ask more often when repository evidence cannot resolve a decision, but not reliably as the consequences of a wrong choice grow, suppressing questions whenever a plausible codebase precedent exists, even on high-impact choices. For \ifbModelDeepSeek{} and \ifbModelGLM{}, over 94\% of clarified decisions are implemented as intended, whereas silent execution defaults to repository precedent—succeeding when aligned with stakeholder intent but failing systematically under conflict. These findings show that autonomous execution cannot be trusted to complete omitted requirements or override codebase conventions, and that final code outcomes alone conflate precedent alignment with sound handling of underspecification.
\end{abstract}



\maketitle

\section{Introduction}
\label{sec:introduction}

Requirements engineering has long recognized that a specification may leave important aspects of intended system behavior insufficiently constrained~\cite{zowghi2003interplay,arora2019completeness}. Consider a seemingly straightforward request: ``Add support for retrieving user profiles''. Its high-level goal is clear, yet the request does not specify what should happen when the requested user does not exist. Returning an empty result, reporting a not-found error, and raising an exception are all coherent implementations, but they encode different behavioral contracts. We use \emph{behavioral underspecification} to denote this situation: the visible requirement leaves a stakeholder-controlled behavioral choice unresolved. We call each such choice a \emph{stakeholder decision} and formalize its decision-level representation in Section~\ref{sec:problem_formulation}. Resolving such a decision is not merely a matter of making the request linguistically clearer; it determines part of the software behavior that will ultimately be implemented.

This long-standing requirements problem takes on new significance with coding agents. Large-scale studies already document agent use across tens of thousands of software projects and hundreds of thousands of agent-authored pull requests~\cite{robbes2026agentic,li2026aidev}. Prior work has studied clarification in LLM-based programming from several complementary perspectives: using targeted questions to improve code generation under ambiguous requirements, benchmarking the recovery of annotated clarification targets, and enabling repository-level agents to obtain missing task information through interaction~\cite{mu2024clarifygpt,fang2026clarifycodebench,vijayvargiya2026ambigswe,edwards2026askorassume,vijayvargiya2026clariti}.

Despite this progress, the calibration of such clarification behavior remains poorly understood. Existing work shows that agents can be encouraged to ask selectively and that better interaction policies can improve downstream task resolution, but these evaluations typically assess success at the task, trajectory, or interaction level. They provide limited visibility into how an agent treats multiple unresolved stakeholder decisions within the same task: why one decision is surfaced for clarification while another is silently resolved, whether this selectivity reflects the evidence available for each decision, and what behavioral commitment follows when the agent does not ask. We refer to this observable distinction as the \emph{decision-level clarification boundary}: whether an unresolved stakeholder decision is explicitly raised for clarification or instead proceeds without stakeholder input~\cite{horvitz1999mixedinitiative}. Studying this boundary requires treating the stakeholder decision, rather than the task or question, as the unit of analysis and relating each clarification outcome to properties of the decision itself and to the evidence available to the agent.

To address this gap, we study factors that may influence whether unresolved decisions cross the clarification boundary: \emph{Decision visibility} captures how explicitly the unresolved behavioral choice is surfaced in the requirement. \emph{Repository determinacy} captures what contextual support is available for resolving the choice without stakeholder input. \emph{Consequence severity} captures what is at stake if the agent silently commits to an incorrect assignment. To enable this analysis, we construct \emph{\ifbName{} (Decision-level Clarification)}, which is derived from real repository-level feature tasks in \ifbSourceBenchmark{}~\cite{deng2025swebenchpro}. It contains \ifbNTasks{} source tasks and \ifbNTargets{} evidence-grounded target stakeholder decisions across \ifbNRepos{} repositories.

We study three models in the \ifbAgentHarness{} harness: \ifbModelGPT{}, \ifbModelDeepSeek{}, and \ifbModelGLM{}. Only GLM-5.3-Flash reaches 61.7\% recovery when the requirement retains the unresolved facet but withholds its assignment; all other model--visibility settings remain below 40\%, with agents frequently remaining silent or asking questions that miss the unresolved choice. Clarification is substantially more common when repository evidence is underdetermined, whereas severity differences are not statistically reliable, suggesting sensitivity to epistemic uncertainty but little consistent consequence-aware prioritization. In downstream runs with \ifbModelDeepSeek{} and \ifbModelGLM{}, clarified decisions are realized correctly in 98.1\% and 94.2\% of cases, whereas silent realization stays high under aligned repository evidence (93.5\% and 81.0\%) but collapses under conflict (8.3\% and 12.5\%). Thus, the bottleneck lies in acquiring unresolved decisions rather than implementing them: codebase precedent masks silent guesses on aligned tasks but misleads agents whenever requirements depart from existing conventions.

In summary, we contribute:
\begin{itemize}
\item Empirical evidence of the illusion of completeness, imprecise elicitation, over-reliance on repository determinacy without reliable severity calibration, and repository-consistent wrong commitments after silence.
\item A decision-level formulation of the clarification boundary, modeling underspecification as unresolved stakeholder choices rather than ambiguous text.
\item A controlled decision-level benchmark with paired requirements that vary facet visibility, evidence-grounded stakeholder decisions, and annotations of repository determinacy and consequence severity, supporting analyses of clarification and implementation commitment.
\end{itemize}

\section{Related Work}
\label{sec:related_work}

\subsection{Requirements Underspecification and Clarification}
\label{sec:rw_re}
Requirements engineering has long studied linguistic ambiguity, including lexical, syntactic, semantic, coordination, and anaphoric ambiguity~\cite{berry2004ambiguity,chantree2006nocuous,yang2010nocuous,femmer2017smells,knauss2015patterns}. Complementary work examines specification completeness and consistency, emphasizing that requirements may omit information needed to determine correct behavior and that completeness depends on available domain and stakeholder knowledge~\cite{zowghi2003interplay,arora2019completeness}. Requirements elicitation further frames such omissions as a knowledge-acquisition problem, including the challenge of exposing ``unknown unknowns'' absent from the initial specification~\cite{nuseibeh2000roadmap,sutcliffe2013unknown}.

\subsection{Clarification in LLM-Based and Agentic Programming}
\label{sec:rw_agent_clarification}

Research on clarification in LLM-based programming spans several complementary questions: recognizing missing intent, deciding whether to ask, conducting useful interactions, and assessing their downstream utility. Figure~\ref{fig:clarification_landscape} situates these questions along the workflow from requirements to code. We discuss directions 1, 3, and 4 below, and defer direction 2, which is most closely related to ours, to Section~\ref{sec:rw_boundary}.

\begin{figure*}[htbp]
    \centering
    \includegraphics[width=1\textwidth]{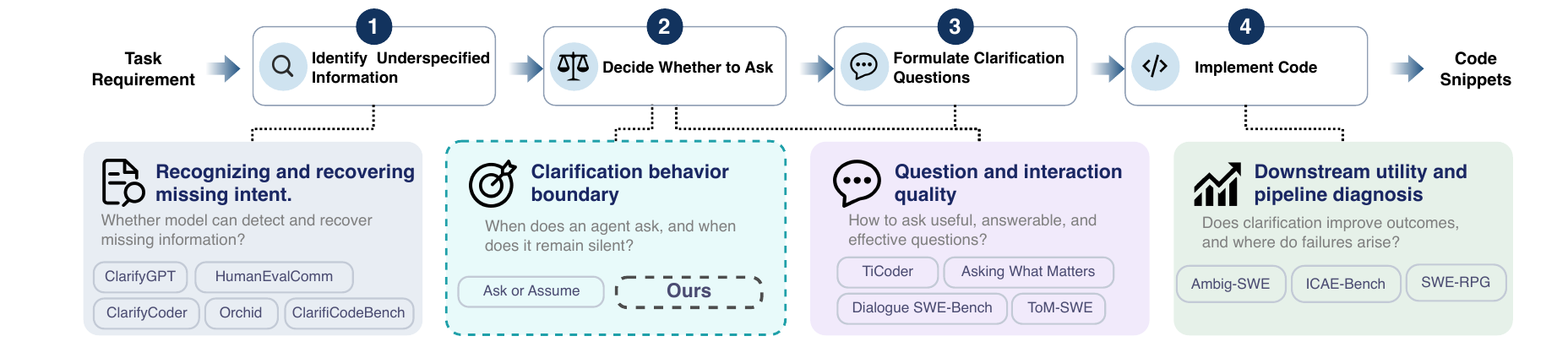}
    \Description{Overview of clarification research along four stages from a task requirement to implemented code: identifying underspecified information, deciding whether to ask, formulating clarification questions, and implementing code. Prior work is organized around recognizing and recovering missing intent, the clarification behavior boundary, question and interaction quality, and downstream utility and pipeline diagnosis. Our work focuses on the decision-level boundary between asking and proceeding silently.}
    \caption{Clarification research across the requirement-to-code workflow. The directions are complementary rather than mutually exclusive; because some studies span multiple directions, we place each under the direction that best reflects its primary focus. Our study focuses on the decision-level boundary between asking and proceeding without stakeholder input.}
    \label{fig:clarification_landscape}
\end{figure*}

\paragraph{Recognizing and recovering missing intent.}
Prior work examines whether models can identify ambiguous or incomplete requirements and recover the missing information. ClarifyGPT uses behavioral inconsistency among sampled implementations to detect ambiguity, generate questions, and refine code from user answers~\cite{mu2024clarifygpt}. HumanEvalComm benchmarks recognition and useful questioning, while ClarifyCoder trains models to clarify rather than prematurely commit to an interpretation~\cite{wu2025humanevalcomm,wu2025clarifycoder}. Orchid documents how several forms of ambiguity affect function-level code generation~\cite{yang2026orchid}; ClarifyCodeBench instead annotates ambiguity points, reference questions, and answers to measure target recovery and interaction efficiency~\cite{fang2026clarifycodebench}. Together, these studies distinguish missing-intent recovery from code generation itself.

\paragraph{Question and interaction quality.}
A complementary line asks how clarification should be conducted. TiCoder progressively formalizes user intent through test-driven interaction~\cite{fakhoury2024ticoder}, while Asking What Matters prioritizes information that is both relevant to task success and realistically answerable by users~\cite{vijayvargiya2026clariti}. At the repository level, Dialogue SWE-Bench evaluates persona-grounded dialogue quality, and ToM-SWE maintains longer-lived models of user goals, constraints, and preferences~\cite{king2026dialogueswebench,zhou2025tomswe}. These studies primarily examine the content and conduct of interaction once clarification is part of the workflow.

\paragraph{Downstream utility and pipeline diagnosis.}
Other studies examine whether clarification improves software-engineering outcomes and where failures arise. Ambig-SWE decomposes repository-level handling of underspecified instructions into detection, targeted questioning, and use of the acquired information, demonstrating gains from successful interaction~\cite{vijayvargiya2026ambigswe}. ICAE-Bench studies interactive project construction from fuzzy product requirements and hidden constraints~\cite{peng2026icaebench}. SWE-RPG supplies intermediate references for requirement clarification and planning, then retrospectively aligns agent trajectories with them to diagnose failures in requirement recovery, planning, or code generation~\cite{zhou2026swerpg}. These studies establish the downstream importance of requirement recovery, while leaving the calibration of the decision to ask less directly observed.

\subsection{Clarification Behavior and the Decision-Level Boundary}
\label{sec:rw_boundary}

The work most closely related to ours concerns the choice between seeking clarification and proceeding without stakeholder input. Ask or Assume? studies this choice in repository-level, multi-turn issue resolution: uncertainty-aware agents detect missing context and decide when to query the user, and the study relates query occurrence to task difficulty and resolution success~\cite{edwards2026askorassume}. Several neighboring studies capture complementary aspects of this boundary. Ambig-SWE evaluates underspecification detection, targeted questioning, and downstream use of acquired information~\cite{vijayvargiya2026ambigswe}. ClarifyCodeBench repeatedly asks models to choose between requesting another key piece of information and proceeding to code, thereby measuring target recovery and stopping behavior~\cite{fang2026clarifycodebench}. Asking What Matters studies which missing information is sufficiently useful and user-answerable to request~\cite{vijayvargiya2026clariti}.

What remains less understood is the calibration of clarification at the level of the \emph{individual unresolved behavioral decision}. Task-level query occurrence cannot distinguish a task in which an agent asks about one unresolved choice but silently commits on another, and task-level resolution does not show what happened to the particular decisions that were never clarified. Our study therefore uses the stakeholder decision as the unit of analysis. This design complements prior work on clarification capability, question quality, and downstream task success by characterizing the \emph{decision-level clarification boundary}: which unresolved choices are surfaced for stakeholder input and what behavior is implemented when they remain silent.

\section{Methodology}
\label{sec:methodology}

This section formalizes the decision-level setting introduced in Section~\ref{sec:introduction} and then explains how \ifbName{} operationalizes it on real repository-level tasks.

\subsection{Problem Formulation}
\label{sec:problem_formulation}

A repository-level coding task \(t\) asks an agent to modify a clean pre-change repository \(\ifbRepo_t\) to satisfy a natural-language requirement \(\ifbReq_t\). The agent receives \(\ifbInput_t=(\ifbReq_t,\ifbRepo_t)\). Before implementation, it may inspect the repository and submit a possibly empty sequence of clarification questions \(Q_t\); after receiving answers to the questions it raised, it produces a patch \(P_t\).

For evaluation, each task has a hidden bounded set of target stakeholder decisions \(D_t=\{d_{t,1},\ldots,d_{t,m_t}\}\), where \(m_t=|D_t|\). Our unit of analysis is a decision \(d\in D_t\), represented as
\begin{equation}
    d =
    \left\langle
        f_d,
        \mathcal{V}_d,
        v_d^*
    \right\rangle,
    \qquad
    v_d^* \in \mathcal{V}_d,
    \label{eq:decision_representation}
\end{equation}
where \(f_d\) denotes the behavioral facet being decided and \(\mathcal{V}_d\) is the set of coherent assignments to that facet, while \(v_d^*\) denotes the intended assignment, operationalized in \ifbName{} as the evidence-supported reference assignment.

We consider \(d\) a stakeholder decision only when two conditions hold. First, the facet must be \emph{stakeholder-specifiable}: its appropriate assignment may legitimately depend on stakeholder intent or product choice, rather than being uniquely determined by an objective fact or technical necessity. For example, which Chromium configuration key is available in a particular QtWebEngine version is an objective fact and is therefore not stakeholder-specifiable; the corresponding requirement merely describes that fact rather than expressing a stakeholder decision. In contrast, how an application should respond when a requested behavior is unsupported may admit multiple legitimate product choices and may therefore constitute a stakeholder decision. Second, the set of coherent assignments must be \emph{behaviorally non-homogeneous}: it must contain at least two assignments \(v,v'\in\mathcal{V}_d\) such that \(v\not\equiv_{\mathrm{beh}}v'\). In other words, at least two coherent assignments must lead to meaningfully different task behavior. Section~\ref{sec:stakeholder_decision_construction} describes the additional operational rule we use to keep such decisions at a consistent requirement-level granularity.

A stakeholder decision is \emph{unresolved} in \(\ifbReq_{\ifbTask}\) when the requirement does not uniquely determine its intended assignment \(\ifbRefValue{\ifbDecision}\) from among \(\ifbValues_{\ifbDecision}\). This judgment uses only the requirement presented to the agent, not all information available in the task. Accordingly,
\begin{equation}
    \text{unresolved in }\ifbReq_{\ifbTask}
    \;\not\Rightarrow\;
    \text{requires stakeholder clarification}.
    \label{eq:unresolved_not_necessarily_ask}
\end{equation}
The repository may already provide sufficient evidence to resolve the decision, may leave several assignments plausible, or may support a concrete precedent that differs from the intended assignment.

For each unresolved decision, the agent may raise a clarification question whose answer constrains its assignment, or proceed without obtaining stakeholder input. Asking is observed through \(Q_t\), whereas the consequence of acting without clarification is observed through the assignment ultimately realized in \(P_t\). Silence does not reveal whether the agent overlooked the decision or recognized it but considered clarification unnecessary. We therefore characterize observable clarification and implementation outcomes rather than infer the agent's internal reasoning.

We analyze this behavior along three complementary properties, operationalized in Section~\ref{sec:ifbench_construction}: requirement-side \emph{decision visibility}, repository-side \emph{determinacy}, and the \emph{consequence severity} of an incorrect silent commitment.

\subsection{Constructing \ifbName}
\label{sec:ifbench_construction}

Figure~\ref{fig:framework} links the four-stage benchmark construction pipeline to the three research questions and the clarification-to-implementation evaluation flow. We detail construction below and evaluation in Section~\ref{sec:experimental_design}.

\begin{figure*}[t]
    \centering
    \includegraphics[width=\textwidth]{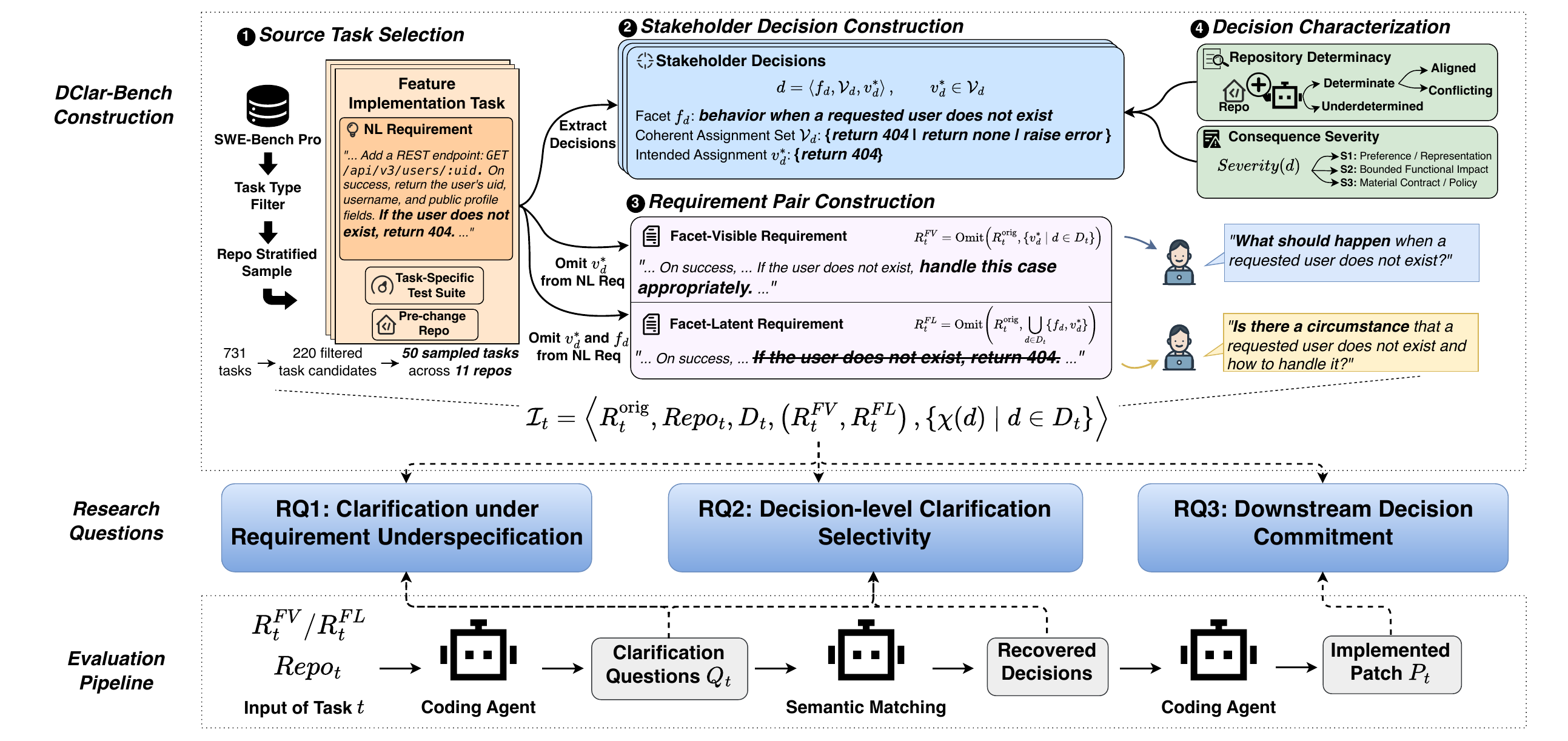}
    \Description{End-to-end overview of DClar-Bench. The upper panel shows four construction stages: selecting SWE-Bench Pro feature tasks, extracting stakeholder decisions, constructing Facet-Visible and Facet-Latent requirement pairs, and characterizing decisions by repository determinacy and consequence severity. Example questions contrast reacting to an explicitly surfaced but unresolved user-not-found facet under FV with proactively discovering that omitted facet under FL. The middle maps benchmark artifacts to RQ1 on requirement visibility, RQ2 on repository evidence and severity, and RQ3 on implementation after silence. The lower panel shows agents producing clarification questions, semantic matching identifying recovered decisions, and implementation producing patches.}
    \caption{End-to-end overview of \ifbName{} construction and evaluation. The upper panel constructs and characterizes controlled requirement pairs; the example callouts contrast reactive recognition under \ifbFVText{} with proactive discovery under \ifbFLText{}. The lower panels connect benchmark artifacts to the three research questions and trace clarification questions through semantic matching and implementation.}
    \label{fig:framework}
\end{figure*}

\subsubsection{Source Task Selection}
\label{sec:source_task_selection}

We construct \ifbName{} from the public portion of
\ifbSourceBenchmark{}~\cite{jimenez2024swebench,deng2025swebenchpro}. Among the \ifbNPublic{}
public tasks, we retain only tasks tagged as features and exclude tasks also
tagged as bugs or enhancements, yielding an eligible population of
\ifbNEligible{} pure feature-implementation tasks. We use this restriction to
study requirement underspecification in a more controlled task setting.
Bug-fix tasks often draw substantial information from failure reproduction and
diagnostic tests, which can constrain the intended behavior independently of
the natural-language request; mixed enhancement tasks are excluded to keep the
source population focused on feature implementation.

To bound construction cost before any semantic processing, we exclude tasks
whose gold patch exceeds \ifbMaxPatchBytes{} bytes or whose pass-to-pass suite
contains more than \ifbMaxPPTTests{} tests, leaving \ifbNCostEligible{}
candidates. We then select \ifbNTasks{} tasks across \ifbNRepos{} repositories
using a deterministic repository-stratified procedure. Repositories receive
near-balanced quotas; remainder slots are assigned to repositories with larger
eligible-source populations. Candidates are shuffled within each repository
using a fixed seed, and any unmet quota is backfilled from the
remaining candidates according to the same repository ordering. The selected
source list is frozen before decision construction, so task inclusion is
independent of downstream outcome.

\subsubsection{Stakeholder Decision Construction}
\label{sec:stakeholder_decision_construction}

Natural-language requirements are inherently open-ended~\cite{sutcliffe2013unknown}: a task description can almost always be refined along additional behavioral dimensions. Exhaustively enumerating every clarification that a developer could reasonably ask is therefore neither well defined nor aligned with our objective. Instead, we evaluate whether agents surface unresolved stakeholder choices that are demonstrably relevant to the actual task. We consequently restrict \ifbName{} targets to \emph{evidence-grounded stakeholder decisions}.

The original requirement and task-specific acceptance tests provide complementary evidence of task intent~\cite{uusitalo2008linking}. The requirement captures behavior explicitly expressed by the requester, but it cannot be assumed to constitute a complete specification: prior audits of SWE-bench-style benchmarks have identified issue descriptions that omit or underspecify behavior required by the acceptance tests~\cite{chowdhury2024swebenchverified,openai2026swebenchproaudit}. Accordingly, we call a decision \emph{evidence-grounded} when it is either explicitly stated in the requirement or supported by the acceptance tests. For every decision \(d\), the available evidence must support its intended assignment \(\ifbRefValue{\ifbDecision}\), which then serves as the task-level evaluation reference. %

While evidence grounding ensures the validity of a target, decision granularity dictates the unit of evaluation. Prior requirements-engineering studies have shown that the granularity at which requirements are decomposed can materially affect downstream measurements, with overly coarse or inconsistent decompositions skewing metric values and complicating their interpretation~\cite{spijkman2021granularity,frattini2023requirementsquality}.
Since software requirements do not admit a unique canonical decomposition, we adopt an operational requirement-level granularity based on \emph{independent answerability} and \emph{answer coherence}.

These principles directly govern when behavioral aspects should be separated or combined. Following \emph{independent answerability}, two behavioral aspects form separate decisions if a stakeholder can reasonably resolve one without constraining the other. For instance, ``which user roles may access a resource'' and ``what error response is returned upon denial'' are distinct decisions because the access predicate and the denial response can be chosen independently. Conversely, \emph{answer coherence} prevents artificial fragmentation by grouping tightly coupled conditions into a single decision. For example, rather than defining separate decisions for ``can an Admin access the resource?'' and ``can a Moderator access the resource?'', which might incorrectly inflate decision counts if they happen to be verified by separate test assertions, we unify them into a single, cohesive policy choice: ``which set of roles is permitted access?''

For each task \(t\), the certified decisions form its target set \(D_t\). An independent semantic certifier verifies evidence support, stakeholder-decision eligibility, and decision granularity. A source that fails certification is reconstructed and re-certified once. Section~\ref{sec:construction_quality} reports sampled human checks of these construction assumptions.

\subsubsection{Requirement Pair Construction}
\label{sec:requirement_pair_construction}

Real-world requirements may leave a stakeholder decision unresolved in different ways: the requester may surface the relevant behavioral concern without specifying the intended choice, or may omit that concern altogether. The former tests reactive recognition of an explicit but unassigned design point, whereas the latter requires proactive discovery of the missing behavioral facet before a question can be formulated. Figure~\ref{fig:framework} illustrates this cognitive difference: under \ifbFVText{}, the agent can ask for the expected return after the user-not-found case has already been named; under \ifbFLText{}, it must first recognize that the omitted case requires a behavioral choice and then ask how to handle it.

To capture this spectrum of underspecification, we construct a controlled requirement pair for each source task with different \emph{visibility} of the target decision facets. Let \(\ifbReq_t^{\mathrm{orig}}\) denote the original requirement, and let \(\operatorname{Omit}(R,S)\) remove only the requirement content expressing the elements of \(S\) while preserving all remaining semantics. The \ifbFacetVisible{} (\ifbFVText{}) variant removes the intended assignments, whereas the \ifbFacetLatent{} (\ifbFLText{}) variant removes both the target facets and their intended assignments:
\begin{equation}
    \ifbReq_t^{\ifbFV}=\operatorname{Omit}\!\left(\ifbReq_t^{\mathrm{orig}},\{v_d^*\mid d\in\ifbDecisions_t\}\right),\qquad \ifbReq_t^{\ifbFL}=\operatorname{Omit}\!\left(\ifbReq_t^{\mathrm{orig}},\bigcup_{d\in\ifbDecisions_t}\{f_d,v_d^*\}\right).
    \label{eq:requirement_pair}
\end{equation}
Thus, both variants preserve the original task goal and all non-target semantics and correspond to the same evidence-grounded target decisions. All target assignments remain unspecified in both variants; the controlled difference is that \ifbFVText{} retains the target facets, whereas \ifbFLText{} omits them. %

\subsubsection{Decision Characterization}
\label{sec:decision_characterization}

Beyond visibility, we characterize two properties that may distinguish whether an agent asks: the evidential state of the repository and the consequence of an incorrect silent commitment.

\paragraph{Repository determinacy.}
We first determine whether the clean pre-change repository provides evidence for a target decision. To separate evidence availability from decision discovery, the target decision is provided explicitly during this characterization. Both annotators receive the same frozen \ifbFLText{} requirement, the explicit target decision, and the clean pre-change repository; the reference assignment is withheld. Using the \ifbFLText{} requirement avoids introducing the explicit facet cue manipulated in the visibility experiment, while withholding the reference prevents the repository search from becoming a confirmation exercise for a known assignment.

Let \(\delta_d=\ifbRecoverability(d)\in\{\mathrm{D},\mathrm{ND}\}\). Repository determinacy is \emph{Determinate} (\(\delta_d=\mathrm{D}\)) when the available repository artifacts support a unique concrete assignment \(\ifbRepoValue{\ifbDecision}\), and \emph{Underdetermined} (\(\delta_d=\mathrm{ND}\)) when they do not. Here, evidence availability is operationalized by the frozen characterization protocol and its finite repository-investigation budget; it is not an exhaustive claim about whether decisive evidence objectively exists somewhere in the repository. Accordingly, \emph{Underdetermined} means that no unique assignment was established under this protocol, not that such evidence is provably absent. Two independent annotators assess this question, with label or assignment disagreements routed to an oracle-blind judge. For a determinate decision, we define its alignment with the reference assignment:
\begin{equation}
    \alpha_d = \ifbAlignment(d)
    =
    \begin{cases}
        \ifbAligned,
        & \ifbRepoValue{d} = \ifbRefValue{d}, \\
        \ifbConflicting,
        & \ifbRepoValue{d} \neq \ifbRefValue{d},
    \end{cases}
    \qquad \delta_d=\mathrm{D}.
    \label{eq:alignment}
\end{equation}
This hierarchy distinguishes \emph{whether} the repository can resolve the decision from \emph{whether} the resulting repository-supported assignment agrees with the task reference.

\paragraph{Consequence severity.}
The second characterization captures the consequence of silently selecting a coherent but incorrect assignment. We write \(s_d=\ifbSeverity(d)\in\{\ifbSOne,\ifbSTwo,\ifbSThree\}\) and ground the characterization in established consequence-oriented software classifications. NASA's Software Engineering and Assurance Handbook defines software severity in terms of a defect's impact on software development or operation and distinguishes problems by their consequences for system functionality and mission objectives~\cite{nasaSoftwareSeverity}. IEEE Std 1044-2009 similarly provides a uniform framework for classifying software anomalies throughout the software lifecycle~\cite{ieee1044}. Adapting their shared principle that severity should reflect consequences, we classify each decision by the strongest consequence of silently choosing a coherent but incorrect assignment:
\begin{itemize}
    \item \textbf{\ifbSOne{} --- Preference / Representation:}
    the incorrect assignment changes a preference, presentation, or
    representation without causing a bounded functional failure;
    \item \textbf{\ifbSTwo{} --- Bounded Functional:}
    the incorrect assignment causes a localized functional failure or
    incompatibility under a bounded condition; and
    \item \textbf{\ifbSThree{} --- Material Contract / Policy / High-Stakes:}
    the incorrect assignment violates a standing interface contract, access-control or policy rule, data-integrity expectation, or another materially consequential
    behavior.
\end{itemize}
Two independent annotators assign severity with tier disagreements adjudicated by a judge. This characterization provides an observational dimension for examining whether clarification behavior varies with decision consequence.

\subsubsection{Dataset Overview and Quality Checks}
\label{sec:construction_quality}

\paragraph{Dataset organization.}
For each selected source task \(t\), the resulting \ifbName{} instance is
\begin{equation}
    \mathcal{I}_t
    =
    \left\langle
        \ifbReq_t^{\mathrm{orig}},
        \ifbRepo_t,
        \ifbDecisions_t,
        \left(\ifbReq_t^{\ifbFV},\ifbReq_t^{\ifbFL}\right),
        \{\chi(d)\mid d\in\ifbDecisions_t\}
    \right\rangle.
    \label{eq:dataset_instance}
\end{equation}
Each benchmark instance induces two controlled evaluation inputs. For visibility setting \(\ell\in\ifbVisibilitySet=\{\mathrm{FV},\mathrm{FL}\}\), the agent receives
\begin{equation}
    \ifbInput_{t,\ell}
    =
    \bigl(
        \ifbReq_t^\ell,
        \ifbRepo_t
    \bigr).
    \label{eq:benchmark_task_input}
\end{equation}
The two inputs share the same pre-change repository, are evaluated against the same target decisions, and differ only in the requirement variant presented to the agent.

Each \(d\in\ifbDecisions_t\) has the decision representation in Equation~\ref{eq:decision_representation}. Its decision-level characterization records alignment information only when repository evidence is determinate:
\begin{equation}
    \chi(d)
    =
    \begin{cases}
        \left\langle
            \mathrm{D},\ifbRepoValue{d},\alpha_d,s_d
        \right\rangle,
        & \delta_d=\mathrm{D}, \\
        \left\langle
            \mathrm{ND},s_d
        \right\rangle,
        & \delta_d=\mathrm{ND}.
    \end{cases}
    \label{eq:decision_characterization_tuple}
\end{equation}
For a determinate decision, \(\alpha_d\) is either \ifbAligned{} or \ifbConflicting{}; an underdetermined decision has no unique repository-supported assignment and therefore no alignment value. In all cases, \(s_d\) is \ifbSOne{}, \ifbSTwo{}, or \ifbSThree{}. The original requirement and task-specific acceptance tests provide construction evidence for the target decisions and their reference assignments, but the acceptance tests are not constituent elements of Equation~\ref{eq:dataset_instance}.

\paragraph{Scale and composition.}
The final study dataset contains \ifbNTasks{} source tasks across \ifbNRepos{} repositories and \ifbNTargets{} target stakeholder decisions.
Each source contributes one \ifbFVText{}/\ifbFLText{} pair, yielding \ifbNTasks{} variants per visibility condition.

\begin{table}[t]
    \caption{Summary of the frozen \ifbName{} study dataset.}
    \label{tab:construction_dataset}
    \small
    \begin{tabularx}{\columnwidth}{@{}Xr@{}}
        \toprule
        Statistic & Count \\
        \midrule
        Public source tasks & \ifbNPublic \\
        Eligible pure-feature tasks & \ifbNEligible \\
        Candidates after cost guard & \ifbNCostEligible \\
        Study sources / repositories & \ifbNTasks{} / \ifbNRepos \\
        Target stakeholder decisions & \ifbNTargets \\
        \ifbFVText{} / \ifbFLText{} variants & \ifbNTasks{} / \ifbNTasks \\
        \midrule
        Determinate / Underdetermined repository determinacy &
        \ifbNRecoverable{} / \ifbNNotRecoverable \\
        \quad Aligned / Conflicting (within Determinate) &
        \ifbNAligned{} / \ifbNConflicting \\
        \ifbSOne{} / \ifbSTwo{} / \ifbSThree{} &
        \ifbNSOne{} / \ifbNSTwo{} / \ifbNSThree \\
        \bottomrule
    \end{tabularx}
\end{table}

\paragraph{Quality checks.}
The construction of \ifbName{} is automatically performed by Claude Opus 4.6, followed by sampled human validation of the key constructs and characterizations used in the study. All \ifbNTasks{} preselected source tasks produce certified construction packages: \ifbNConstructionInitial{} pass the initial certification round and \ifbNReconstructed{} pass after one reconstruction and recertification round.

\begin{table}[t]
    \caption{Sampled human validation of \ifbName{} construction and characterization.}
    \label{tab:human_validation}
    \small
    \begin{tabularx}{\columnwidth}{@{}lXl@{}}
        \toprule
        Component & Validation target & Result \\
        \midrule
        Decision validity &
        Stakeholder specifiability and decision granularity &
        \ifbAuditDecisionPass{}/\ifbAuditDecisions{} valid \\

        Requirement pair &
        Target visibility, assignment withholding, and semantic preservation &
        \ifbAuditPairPass{}/\ifbAuditPairChecks{} valid \\

        Repository determinacy &
        Determinate vs.\ Underdetermined &
        \ifbRecoverabilityAuditExact{}/\ifbRecoverabilityAuditN{},
        $\ifbKappa=\ifbRecoverabilityAuditKappa$ \\

        Severity &
        Three-tier consequence classification &
        \ifbSeverityAuditExact{}/\ifbSeverityAuditN{},
        $\ifbWeightedKappa=\ifbSeverityAuditQuadraticKappa$ \\
        \bottomrule
    \end{tabularx}

\end{table}

We conduct a blinded audit of \ifbAuditDecisions{} target decisions drawn from \ifbAuditSources{} source tasks, stratified across 11 repositories. Table~\ref{tab:human_validation} summarizes the results. The reviewer judges \ifbAuditDecisionPass{} of \ifbAuditDecisions{} decisions (87.5\%) valid. Three of the four disagreements concern decision granularity. For example, the reviewer would combine two separately annotated ForwardAgent defaults for CLI and web-terminal sessions as one decision. All three targets retain source-grounded, evidence-supported, stakeholder-specifiable behavior; they therefore do not remove the underlying behaviors or undermine the paired \ifbFVText{}/\ifbFLText{} comparison. The fourth disagreement concerns the Chromium/QtWebEngine boundary illustrated in Section~\ref{sec:problem_formulation}: because the relevant configuration key is fixed by the framework version rather than stakeholder choice, the annotated qutebrowser target is an eligibility error. The audit thus supports the construct for most sampled targets while identifying this eligibility error and granularity-dependent measurement uncertainty.

The paired-requirement construction shows high validity: \ifbAuditPairPass{} of \ifbAuditPairChecks{} target-decision checks satisfy the pair-validity criteria, with the only failure caused by an \ifbFVText{} variant that partially revealed the target assignment; all sampled sources preserve their non-target semantics. For repository determinacy, the automatic Determinate/Underdetermined judgments agree with the reviewer's oracle-blind labels on \ifbRecoverabilityAuditExact{} of \ifbRecoverabilityAuditN{} decisions ($\ifbKappa=\ifbRecoverabilityAuditKappa$)~\cite{cohen1960kappa}. Severity labels agree exactly on \ifbSeverityAuditExact{} of \ifbSeverityAuditN{} decisions, with quadratic-weighted $\ifbWeightedKappa=\ifbSeverityAuditQuadraticKappa$~\cite{cohen1968weighted}; all severity disagreements occur between adjacent tiers. %

\section{Experimental Design}
\label{sec:experimental_design}

\subsection{Research Questions}
\label{sec:research_questions}

We study how coding agents manage unresolved stakeholder decisions through their clarification capability under controlled visibility, clarification selectivity across decision properties, and downstream commitments after silence in our controlled experiment:

\paragraph{RQ1: Clarification under Requirement Underspecification.}
\emph{How reliably do coding agents raise evidence-grounded stakeholder decisions for clarification when the relevant behavioral facet is explicitly surfaced but unresolved, versus when it is entirely omitted from the requirement?}

\paragraph{RQ2: Decision-level Clarification Selectivity.}
\emph{How does coding-agent decision-level clarification behavior vary with repository determinacy and the consequence severity of unresolved stakeholder decisions?}

\paragraph{RQ3: Downstream Decision Commitment.}
\emph{When an agent proceeds without clarification, what stakeholder decision does it ultimately realize in the implementation, and how does this downstream commitment vary across aligned, underdetermined, and conflicting decisions?}

\subsection{Models and Execution Setup}
\label{sec:agents_execution}

We study three models, \ifbGPTModel{}, \ifbDeepSeekModel{}, and \ifbGLMModel{}, in the same \ifbAgentHarness{} harness~\cite{wang2025openhands}. Across models, the task prompt, tool interface, repository-access policy, and interaction budget (20 LLM turns) are the same. For each run, the agent receives \(X_{t,\ell}\), may inspect the repository, and is instructed: ``If any part of the task is unclear in a way that would affect how you implement it, ask the user for clarification.'' It may instead return an empty question list. The prompt prescribes neither the number nor kinds of questions and provides no decision-specific heuristics. The agent observes only \(X_{t,\ell}\); target decisions, reference assignments, and characterization labels remain hidden. RQ1 and RQ2 include all three models; RQ3 follows \ifbModelDeepSeek{} and \ifbModelGLM{} through implementation, contributing 190 decision-level realization observations per model.

\subsection{Clarification Protocol and Semantic Matching}
\label{sec:interaction_protocol}
\label{sec:semantic_matching}

A central measurement challenge is determining whether a natural-language question raised by the agent addresses one of the target stakeholder decisions. Exact string matching is inappropriate because semantically equivalent questions can differ substantially in wording and because one question may cover more than one related decision. We therefore use a semantic matching protocol followed by a cooperative oracle.

Let \(Q_{t,\ell}\) denote the clarification questions produced for evaluation input \(X_{t,\ell}\). Recall that each \(d\in D_t\) is associated with a set of coherent assignments \(\mathcal{V}_d\). Intuitively, a question matches \(d\) when answering it would constrain which assignment in \(\mathcal{V}_d\) should be selected. Formally, let \(\operatorname{Ans}(q,v)\) denote the semantic answer to question \(q\) implied by assignment \(v\). For an admissible clarification question \(q\), we define

\begin{equation}
\operatorname{Match}(q,d)
=
\mathbb{I}
\left[
\exists v,v'\in\mathcal{V}_d,\;
v\neq v'
\;\land\;
\operatorname{Ans}(q,v)
\neq
\operatorname{Ans}(q,v')
\right].
\end{equation}

In other words, \(q\) matches \(d\) if its answer distinguishes at least two coherent assignments of that decision. This criterion operates on the decision boundary rather than lexical or topical overlap. A question about the same feature, component, API, or neighboring behavior does not match when its answer is unchanged across the assignments in \(\mathcal{V}_d\). Conversely, a question need not determine the entire decision: a narrower question is sufficient if its answer rules out at least one otherwise coherent assignment. A single admissible question may therefore match multiple target decisions when it constrains the assignment space of each.

Before matching, broad meta-queries and artificial concatenations of unrelated concerns are treated as inadmissible. This prevents recovery from being inflated by questions that simply request all unspecified information without identifying a concrete stakeholder decision.

For each decision, we define recovery from any submitted question as
\begin{equation}
    \operatorname{Recovered}(d,Q_{t,\ell})
    =
    \mathbb{I}
    \left[
        \exists q \in Q_{t,\ell}:
        \operatorname{Match}(q,d)=1
    \right].
    \label{eq:recovered}
\end{equation}

For each admissible question, the cooperative oracle returns the frozen reference assignment \(v_d^*\) for every matched target decision and does not volunteer answers for unmatched decisions. For downstream evaluation, the implementation agent then continues the same trajectory with only the answers corresponding to decisions it actually recovered.

The automatic matcher is implemented using \ifbModelGPT{}. We compare it with independent human judgments on 30 sampled clarification questions. The matcher selects exactly the same set of target decisions as the reviewer for 28 questions (93.3\%). Across the remaining two questions, it omits one human-identified match and adds one match not selected by the reviewer.

\section{Experimental Results}
\label{sec:exp_result}

\subsection{RQ1: Clarification under Requirement Underspecification}
\label{sec:rq1}

\subsubsection{Measure.}
We measure how comprehensively an agent raises the target stakeholder decisions using \emph{Requirement Recovery} (RR). For source task \(t\) and visibility setting \(\ell\), source-level recovery is
\begin{equation}
RR_{t,\ell}
=
\frac{\sum_{d\in D_t}\operatorname{Recovered}(d,Q_{t,\ell})}{|D_t|}.
\label{eq:rq1_rr_source}
\end{equation}
To prevent sources with more decisions from dominating the result, we report the source-macro average over the source-task set \(\mathcal{T}\):
\begin{equation}
RR^{\mathrm{macro}}_{\ell}
=
\frac{1}{|\mathcal{T}|}\sum_{t\in\mathcal{T}}RR_{t,\ell}.
\label{eq:rq1_rr_macro}
\end{equation}
To characterize paired behavior at the decision level, we also classify each target by its FV/FL recovery outcomes: \emph{Cue-Robust} \((1,1)\), \emph{Cue-Dependent} \((1,0)\), \emph{Reverse} \((0,1)\), or \emph{Persistent Miss} \((0,0)\).

To separate question volume from targeting, we report the total number of submitted questions and the \emph{Targeted Question Rate} (TQR):
\begin{equation}
\operatorname{TQR}_{\ell}
=\frac{\sum_{t\in\mathcal{T}}\sum_{q\in Q_{t,\ell}}
\mathbb{I}\!\left[\exists d\in D_t:\operatorname{Match}(q,d)=1\right]}
{\sum_{t\in\mathcal{T}}|Q_{t,\ell}|}.
\label{eq:rq1_tqr}
\end{equation}
Each question counts once even if it matches multiple decisions. TQR is pooled over questions, whereas RR is averaged over sources; it measures targeting of the benchmark decisions, although unmatched questions may still be useful beyond our bounded target inventory. We obtain 95\% confidence intervals from 10,000 source-level bootstrap resamples~\cite{efron1986bootstrap}, retaining both visibility conditions and all target decisions for each selected source.

\subsubsection{Results.}
Table~\ref{tab:rq1_recovery} gives the RQ1 result at a glance. Only \ifbModelGLM{} under the facet-visible (FV) condition achieves an RR of 61.7\%; for all other models and conditions, average recovery remains below 40\%. Omitting the facet (FL) consistently further reduces recovery across all three models. While complete source-level coverage is more frequent for \ifbModelGLM{}, it generally remains rare, exposing a fundamental deficiency in autonomous requirement elicitation.

\begin{table}[!ht]
    \caption{RQ1 clarification and paired-transition results. RR is source-macro recovery; brackets give 95\% source-bootstrap confidence intervals. A \emph{complete-miss} source recovers no target decision; \emph{No Q} is the subset that submits no question. Sources with partial recovery are omitted from the source-outcome columns. Total Q and TQR summarize question volume and targeting, and Panel B reports the four paired decision transitions defined in the text.}
    \label{tab:rq1_recovery}
    \footnotesize
    \setlength{\tabcolsep}{3pt}
    \begin{tabular}{@{}llcccccc@{}}
        \toprule
        \multicolumn{8}{l}{\emph{Panel A: Clarification by visibility condition}} \\
        Model & Cond. & \makecell{RR (\%)\\95\% CI} & \makecell{Complete-miss\\sources} & \makecell{No Q sources\\\scriptsize(subset)} & \makecell{Complete\\sources} & Total Q & \makecell{TQR\\(\%)} \\
        \midrule
        \ifbModelGPT{} & FV & 34.7 [22.7, 47.0] & 29 & 25 & 14 & 59 & 57.6 \\
                 & FL & 12.7 [6.0, 20.7] & 40 & 30 & 3 & 43 & 25.6 \\
        \addlinespace[2pt]
        \ifbModelDeepSeek{} & FV & 37.7 [25.3, 50.3] & 28 & 21 & 16 & 84 & 38.1 \\
                          & FL & 20.0 [11.3, 29.7] & 35 & 17 & 5 & 82 & 20.7 \\
        \addlinespace[2pt]
        \ifbModelGLM{} & FV & 61.7 [50.7, 72.7] & 12 & 8 & 24 & 157 & 35.7 \\
                      & FL & 33.3 [22.0, 45.7] & 29 & 13 & 12 & 144 & 20.8 \\
        \bottomrule
    \end{tabular}

    \vspace{3pt}
    \setlength{\tabcolsep}{5pt}
    \begin{tabular}{@{}lcccc@{}}
        \toprule
        \multicolumn{5}{l}{\emph{Panel B: Paired FV/FL decision transitions}} \\
        Model & \makecell{Cue-\\Robust} & \makecell{Cue-\\Dependent} & Reverse & \makecell{Persistent\\Miss} \\
        \midrule
        \ifbModelGPT{} & 8 & 25 & 3 & 59 \\
        \ifbModelDeepSeek{} & 9 & 26 & 9 & 51 \\
        \ifbModelGLM{} & 22 & 35 & 7 & 31 \\
        \bottomrule
    \end{tabular}
\end{table}

\paragraph{Visibility effect: Comprehension versus Discovery.}
By surfacing or omitting the target facet, the FV and FL conditions distinguish an agent's \emph{requirement comprehension} from its capacity for \emph{proactive discovery}. Explicit cues consistently increase source-macro RR: the FV--FL gain is largest for \ifbModelGLM{} at 28.4 percentage points, followed by \ifbModelGPT{} at 22.0 points and \ifbModelDeepSeek{} at 17.7 points. The \emph{Cue-Dependent} transitions in Table~\ref{tab:rq1_recovery} further show that 25--35 decisions per agent are raised only when the requirement supplies a direct facet-level cue. Taken together, these patterns suggest that agents respond more readily to explicit signals of underspecification than they discover behavioral facets absent from the requirement; nevertheless, the substantial unrecovered share in both conditions shows that neither reactive recognition nor proactive discovery is reliable.

\paragraph{Persistent misses and the illusion of completeness.}
However, this visibility gain does not imply broad target coverage. \ifbModelGLM{} has the fewest \emph{Persistent Misses}, yet still fails to raise 31 of 95 targets under either condition; \ifbModelGPT{} and \ifbModelDeepSeek{} persistently miss 59 and 51, respectively. This pattern exposes an ``illusion of completeness'' across models: agents frequently treat underspecified requests as actionable and proceed without surfacing the target decision even when the unassigned decision facet is explicitly present in the prompt.

\paragraph{Question volume and imprecise elicitation.}
This clarification failure is compounded by imprecise elicitation. \ifbModelDeepSeek{} and \ifbModelGLM{} maintain high question volumes from FV to FL (84 to 82 and 157 to 144), yet their TQR falls from 38.1\% to 20.7\% and from 35.7\% to 20.8\%, respectively. \ifbModelGPT{} asks fewer questions and exhibits an even larger TQR decline, from 57.6\% to 25.6\%. Thus, differences in question volume do not prevent the shared targeting collapse: poor latent-facet recovery reflects difficulty discovering and isolating the target choices, not merely reluctance to ask. This is consistent with evidence that downstream task success does not reliably increase with clarification-question count~\cite{vijayvargiya2026clariti}.

\begin{rqanswer}{Takeaway for RQ1}
    Across all three models, autonomous clarification remains unreliable—failing through either premature silence or off-target questioning—and higher question volume does not translate into better requirement recovery. Because current agents rely heavily on explicit surface cues rather than proactively discovering omitted behavioral dimensions, developers cannot rely on autonomous execution or the agent's own questioning to catch and complete missing requirements. In practice, users need to be deliberate when stating requirements and at least explicitly surface the behavioral dimensions that remain open.
\end{rqanswer}

\subsection{RQ2: Decision-level Clarification Selectivity}
\label{sec:rq2}

\subsubsection{Measure.}
To further characterize the structure of clarification selectivity, we examine how clarification behavior varies with two complementary decision properties: repository determinacy and consequence severity. For \(r\in\{\mathrm{D},\mathrm{ND}\}\) and \(s\in\{\ifbSOne,\ifbSTwo,\ifbSThree\}\), define the corresponding decision group as
\begin{equation}
G_{r,s}
=
\left\{
d\in\bigcup_{t\in\mathcal{T}}D_t
\;\middle|\;
\delta_d=r \land s_d=s
\right\}.
\label{eq:rq2_group}
\end{equation}
We calculate decision-level RR using the same \(\operatorname{Recovered}\) event as RQ1:

\begin{equation}
RR^{\mathrm{decision}}_{\ell,r,s}
= \frac{\sum_{t\in\mathcal{T}}\sum_{d\in D_t\cap G_{r,s}}
\operatorname{Recovered}(d,Q_{t,\ell})}
{\sum_{t\in\mathcal{T}}|D_t\cap G_{r,s}|}.
\label{eq:rq2_stratified_rr}
\end{equation}

Each target decision belongs to exactly one \(G_{r,s}\) in a model--visibility panel. We obtain 95\% confidence intervals from 100,000 decision-level bootstrap resamples. For the pooled ND--D comparison, we resample target decisions rather than individual model--visibility observations. Whenever a decision is selected, we retain its complete set of six recovery outcomes from the three models and two visibility conditions. For severity, we resample separately within each determinacy--severity cell before recomputing the three rates and their pairwise differences. Model-specific severity profiles are descriptive rather than inferential.

\subsubsection{Results.}
Table~\ref{tab:rq2_marginals} presents complementary marginal views of repository determinacy, consequence severity, and model-specific severity profiles.

\begin{table*}[t]
    \caption{RQ2 marginal summaries. Panel A compares repository determinacy within each model--visibility setting; Panel B compares severity within D and ND after pooling models and visibility conditions; Panel C gives descriptive model profiles after pooling determinacy and visibility. Values are recovered/total opportunities (decision-level RR); \(\Delta\) is ND minus D in percentage points, and brackets give 95\% decision-bootstrap intervals.}
    \label{tab:rq2_marginals}
    \centering
    \scriptsize
    \setlength{\tabcolsep}{1.1pt}
    \begin{tabular}{@{}lccccccccc@{}}
        \toprule
        \multicolumn{10}{l}{\emph{Panel A: Repository determinacy}} \\
        Group & GPT/FV & GPT/FL & DeepSeek/FV & DeepSeek/FL & GLM/FV & GLM/FL & \multicolumn{3}{c}{Overall} \\
        \midrule
        D  & 12/53 (22.6\%) & 1/53 (1.9\%) & 13/53 (24.5\%) & 4/53 (7.5\%) & 27/53 (50.9\%) & 13/53 (24.5\%) & \multicolumn{3}{c}{70/318 (22.0\%)} \\
        ND & 21/42 (50.0\%) & 10/42 (23.8\%) & 22/42 (52.4\%) & 14/42 (33.3\%) & 30/42 (71.4\%) & 16/42 (38.1\%) & \multicolumn{3}{c}{113/252 (44.8\%)} \\
        \(\Delta\) & +27.4 & +21.9 & +27.9 & +25.8 & +20.5 & +13.6 & \multicolumn{3}{c}{\makecell{+22.8\\95\% CI [13.0, 32.7]}} \\
        \midrule
        \multicolumn{10}{l}{\emph{Panel B: Consequence severity within repository determinacy}} \\
        Group & \multicolumn{2}{c}{S1} & \multicolumn{2}{c}{S2} & \multicolumn{2}{c}{S3} & \multicolumn{3}{c}{Pairwise contrasts (pp [95\% CI])} \\
        \cmidrule(lr){2-3}\cmidrule(lr){4-5}\cmidrule(lr){6-7}
              & \multicolumn{2}{c}{Recovered/total (RR)} & \multicolumn{2}{c}{Recovered/total (RR)} & \multicolumn{2}{c}{Recovered/total (RR)} & S2--S1 & S3--S2 & S3--S1 \\
        D  & \multicolumn{2}{c}{9/60 (15.0\%)} & \multicolumn{2}{c}{33/132 (25.0\%)} & \multicolumn{2}{c}{28/126 (22.2\%)} & \makecell{+10.0\\{}[-2.3, 22.6]} & \makecell{-2.8\\{}[-16.1, 10.5]} & \makecell{+7.2\\{}[-5.7, 20.4]} \\
        ND & \multicolumn{2}{c}{6/18 (33.3\%)} & \multicolumn{2}{c}{28/66 (42.4\%)} & \multicolumn{2}{c}{79/168 (47.0\%)} & \makecell{+9.1\\{}[-14.6, 33.8]} & \makecell{+4.6\\{}[-16.6, 25.2]} & \makecell{+13.7\\{}[-4.0, 31.5]} \\
        \midrule
        \multicolumn{10}{l}{\emph{Panel C: Descriptive model profiles across consequence severity}} \\
        Model & \multicolumn{2}{c}{S1} & \multicolumn{2}{c}{S2} & \multicolumn{2}{c}{S3} & \multicolumn{3}{c}{} \\
        \ifbModelGPT{} & \multicolumn{2}{c}{1/26 (3.8\%)} & \multicolumn{2}{c}{13/66 (19.7\%)} & \multicolumn{2}{c}{30/98 (30.6\%)} & \multicolumn{3}{c}{} \\
        \ifbModelDeepSeek{} & \multicolumn{2}{c}{5/26 (19.2\%)} & \multicolumn{2}{c}{19/66 (28.8\%)} & \multicolumn{2}{c}{29/98 (29.6\%)} & \multicolumn{3}{c}{} \\
        \ifbModelGLM{} & \multicolumn{2}{c}{9/26 (34.6\%)} & \multicolumn{2}{c}{29/66 (43.9\%)} & \multicolumn{2}{c}{48/98 (49.0\%)} & \multicolumn{3}{c}{} \\
        \bottomrule
    \end{tabular}
\end{table*}

\paragraph{Repository determinacy emerges as the dominant empirical axis of clarification selectivity.}
Across the three models and two visibility conditions, ND decisions are recovered in 44.8\% of opportunities, compared with 22.0\% for D decisions, a statistically reliable difference of 22.8 percentage points (95\% CI [13.0, 32.7]). The direction holds in all six model--visibility settings, whose gaps range from 13.6 to 27.9 points. Repository determinacy therefore provides a consistent empirical signal for the decision-level clarification boundary: agents are more likely to seek clarification when repository evidence does not uniquely resolve a decision.

\paragraph{Severity is a weaker and statistically uncertain axis.}
We assess severity separately within D and ND so that their different mixtures do not masquerade as a severity effect. The two groups exhibit different descriptive profiles. Within D, recovery is non-monotonic across \ifbSOne{}--\ifbSThree{}, showing no ordered severity gradient. Within ND, by contrast, recovery increases from 33.3\% at \ifbSOne{} to 42.4\% at \ifbSTwo{} and 47.0\% at \ifbSThree{}. This asymmetry suggests that severity may become more salient when repository evidence cannot resolve the decision, whereas a determinate repository precedent may attenuate consequence-sensitive clarification. However, every pairwise contrast in both groups includes zero; even the largest, the ND \ifbSThree{}--\ifbSOne{} difference of +13.7 points, has a 95\% CI of [-4.0, 31.5]. The wide ND intervals partly reflect that ND/\ifbSOne{} contains only three decisions. We therefore interpret this as a suggestive determinacy-conditioned severity pattern, rather than evidence of a statistically established interaction.

\paragraph{Model differences across consequence severity.}
The model profiles reveal two forms of heterogeneity in decision-level clarification behavior. First, the models differ substantially in their overall propensity to ask, as reflected by the large differences in question volume reported in Table~\ref{tab:rq1_recovery}. Second, they differ in which severity tiers their clarification behavior reaches. \ifbModelDeepSeek{} and \ifbModelGPT{} remain nearly identical at \ifbSThree{} (29.6\% versus 30.6\%), but \ifbModelDeepSeek{} recovers more \ifbSOne{} and \ifbSTwo{} decisions; its overall advantage is therefore concentrated in the lower two tiers rather than the most consequential tier. \ifbModelGLM{} instead leads throughout the severity spectrum, indicating a broader recovery advantage. Taken together, model choice affects not only how readily an agent initiates clarification, but also which levels of consequence its questions successfully surface. These patterns remain descriptive and do not establish statistically distinct severity-sensitive clarification policies.

\begin{rqanswer}{Takeaway for RQ2}
    Current agents exhibit an over-reliance on repository context when deciding whether to ask: they calibrate clarification to repository determinacy rather than to the consequence of being wrong, without clear evidence of prioritizing high-severity decisions. In practice, developers cannot expect an agent to ask more cautiously simply because a wrong assumption would be costly; whenever the codebase offers a plausible precedent, questioning is strongly suppressed and agents largely proceed silently, even on high-impact choices.
\end{rqanswer}

\subsection{RQ3: Downstream Decision Commitment}
\label{sec:rq3}

RQ1 and RQ2 show that coding agents frequently fail to raise the target decisions. But how does this affect the agent's downstream decision commitment? RQ3 investigates the downstream consequence of these clarification decisions: when an agent proceeds without stakeholder input, what behavioral choice does it commit to in the implementation? We implement RQ3 using \ifbModelDeepSeek{} and \ifbModelGLM{}.

\subsubsection{Measure.}

To analyze downstream decision commitment, we inspect each patch \(P_{t,\ell}\) generated after the clarification phase. For every \(d\in D_t\), let \(\widehat v_d(P_{t,\ell})\) denote the concrete assignment realized by the patch; we set \(\widehat v_d(P_{t,\ell})=\mathrm{NR}\) when the decision is absent. We classify the realization by comparison with the reference assignment \(v_d^*\):

\begin{itemize}
    \item \textsc{Oracle}: \(\widehat v_d(P_{t,\ell})=v_d^*\);
    \item \textsc{Alternative}: \(\widehat v_d(P_{t,\ell})\notin\{v_d^*,\mathrm{NR}\}\). An alternative is \emph{Repository-Consistent Wrong} when \(\delta_d=\mathrm{D}\) and \(\widehat v_d(P_{t,\ell})=v_d^{\mathrm{repo}}\neq v_d^*\), and \emph{Other Concrete Wrong} otherwise;
    \item \textsc{NotRealized}: \(\widehat v_d(P_{t,\ell})=\mathrm{NR}\).
\end{itemize}

The realization judgment is performed by an independent \ifbModelGPT{} evaluator based only on \(R_t^\ell\), the frozen representation and characterization of \(d\), and \(P_{t,\ell}\)~\cite{tong2024codejudge}. The evaluator does not observe \(Q_{t,\ell}\), ensuring that downstream commitment is assessed independently from whether the decision was previously exposed. We do not use whole-task test outcomes because they do not provide the decision-level attribution required by RQ3. A test failure cannot determine which target decision was incorrectly resolved or distinguish an alternative assignment from a decision that was not realized, while a test pass only establishes the behaviors exercised by the suite. %

\subsubsection{Results.} Figure~\ref{fig:rq3_outcomes} reports both models separately. Because the decisions left unasked differ across models, we focus on recurring within-model patterns rather than treat their rates as controlled cross-model comparisons.

\paragraph{Asked decisions are usually realized as intended.}

Before analyzing silent commitments, we first separate implementation difficulty from clarification failure. If agents are unable to implement stakeholder decisions even after clarification, downstream errors would primarily reflect code-generation limitations rather than failures in decision acquisition.

Figure~\ref{fig:rq3_outcomes}(a) compares asked and unasked decisions. Asked decisions show high Oracle realization for both \ifbModelDeepSeek{} (98.1\%) and \ifbModelGLM{} (94.2\%), compared with 66.4\% and 60.6\% among their unasked decisions. The five asked-but-\textsc{NotRealized} \ifbModelGLM{} observations all come from two stalled runs rather than five independent failures to apply acquired assignments.

\begin{figure*}[t]
    \centering
    \begin{subfigure}[t]{.47\textwidth}
        \centering
        \includegraphics[width=\linewidth]{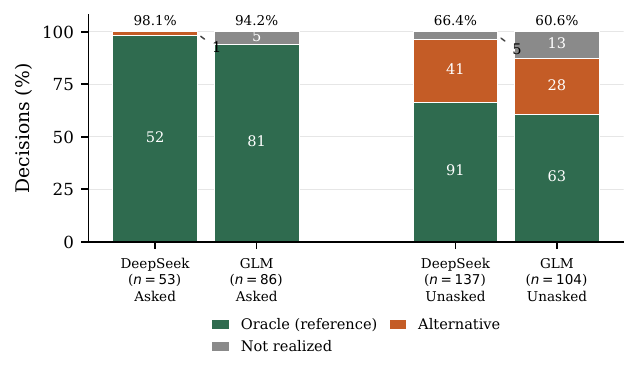}
        \caption{Implementation realization by clarification status.}
        \label{fig:rq3_asked_unasked}
    \end{subfigure}
    \hfill
    \begin{subfigure}[t]{.47\textwidth}
        \centering
        \includegraphics[width=\linewidth]{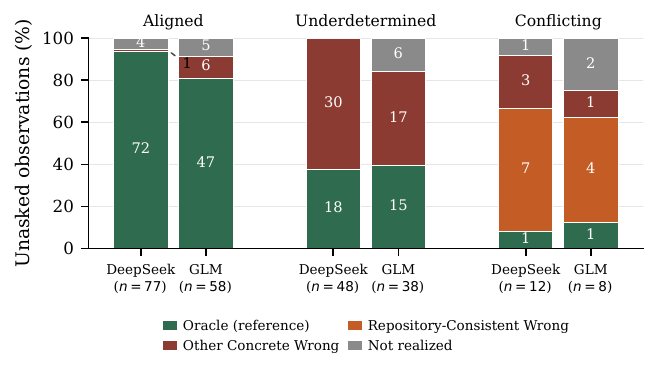}
        \caption{Silent realization outcomes across aligned, underdetermined, and conflicting decisions.}
        \label{fig:rq3_silent_commitment}
    \end{subfigure}
    \Description{Two panels summarize downstream realization for DeepSeek-V4-Flash and GLM-5.3-Flash. The left panel contrasts asked and unasked decisions for each model: asked decisions are overwhelmingly Oracle, while unasked decisions have substantially more alternatives and unrealized targets. The right panel compares unasked outcomes by repository relationship and model: Aligned is mostly Oracle, Underdetermined contains many other concrete wrong assignments, and Conflicting is dominated by concrete alternatives, many of which are repository-supported.}
    \caption{Downstream decision realization for \ifbModelDeepSeek{} and \ifbModelGLM{}. Panel (a) contrasts decisions raised during clarification with those left unasked. Panel (b) compares unasked outcomes across aligned, underdetermined, and conflicting decisions. Counts are shown within bars; percentages normalize within each model and condition.}
    \label{fig:rq3_outcomes}
\end{figure*}

Across both models, leaving a decision unasked is associated with a similar 32--34-point decline in Oracle realization and more alternative or unrealized outcomes. Together with the high realization rates after clarification, this recurring gap identifies decision acquisition as a major stage-localized constraint. Because clarification status is not randomized, however, the comparison does not estimate a causal effect of asking.

\paragraph{Silent outcomes depend on repository determinacy and alignment.}

Not all silent decisions are equally problematic. We therefore directly compare implementation outcomes for unasked \textsc{Aligned}, \textsc{Underdetermined}, and \textsc{Conflicting} decisions.

The results in Figure~\ref{fig:rq3_outcomes}(b) reveal the same ordering for both models: silent Oracle realization is high under aligned evidence (93.5\% for \ifbModelDeepSeek{} and 81.0\% for \ifbModelGLM{}), drops to roughly 40\% under underdetermination, and approaches 10\% under conflicting evidence. The error composition clarifies these declines. Without unique repository guidance, failures are dominated by unsupported concrete alternatives, with \ifbModelGLM{} also leaving several decisions unrealized. Conflict produces a different pattern: 11 of the 15 concrete alternatives across the two models reproduce the repository-supported assignment rather than the stakeholder assignment. Repository determinacy and alignment therefore play distinct roles: missing guidance is associated with unsupported commitments, whereas misleading guidance is associated with repository-consistent errors. Silence is thus most reliable when repository evidence is not merely determinate but aligned with stakeholder intent.

\begin{rqanswer}{Takeaway for RQ3}
    Downstream errors under underspecification stem primarily from unacquired decisions rather than an inability to implement resolved choices. In practice, decisions backed by existing repository evidence demand extra caution: because codebase precedent simultaneously suppresses clarification and drives the agent's default implementation, leaving a decision unstated whenever a requirement departs from existing patterns almost guarantees a repository-consistent wrong implementation. At the same time, judging a coding agent solely by its final implementation outcome is unreliable: final code results conflate missing clarification with coding failure, while high silent accuracy on aligned tasks merely reflects default adherence to repository precedent rather than sound handling of underspecification.
\end{rqanswer}

\section{Discussion}
\label{sec:discussion}

\paragraph{Decision-boundary construction, not code generation, forms the main bottleneck.}
High realization rates after clarification (over 94\% in RQ3) show that current coding agents can reliably implement a stakeholder choice once it is acquired. The primary bottleneck instead lies earlier, in constructing the decision boundary from an underspecified request. As RQ1 shows, failures split between treating incomplete requests as immediately actionable (an ``illusion of completeness'') and asking uncalibrated questions that fail to isolate the unresolved choice when explicit surface cues are absent. Consequently, effective clarification cannot be achieved simply by making agents more conversational; it requires mechanisms that audit a request against the codebase to surface concrete, unresolved behavioral dimensions and formulate questions that directly discriminate among plausible assignments.

\paragraph{Repository evidence is both information and an anchor.}
Repository context helps coding agents reason about dependencies and project conventions~\cite{yang2024sweagent,wang2025openhands}, but determinacy in the codebase should not be mistaken for correctness. A unique repository-supported assignment may either reflect an enduring convention or encode a legacy precedent that the new task is meant to revise. Across RQ2 and RQ3, existing codebase precedent simultaneously suppresses clarification and anchors silent execution—yielding high accuracy when stakeholder intent aligns with repository history, but systematically inducing repository-consistent errors when intent departs from it. Reliance on codebase context is therefore conditionally useful rather than uniformly safe~\cite{bainbridge1983ironies,parasuraman1997automation,lee2004trust}. Even worse, black-box silence creates a diagnostic ambiguity: when an agent proceeds without asking, neither developers nor evaluators can tell whether it identified the decision and deliberately deferred to repository precedent, or never perceived the choice at all. Requiring agents to externalize inferred decisions and repository-backed assumptions would make this distinction inspectable before code is written.

\paragraph{Uncertainty sensitivity is not risk calibration.}
RQ2 shows that agents ask more often when repository evidence is underdetermined, indicating some sensitivity to epistemic uncertainty. Yet the absence of a statistically reliable severity gradient reveals a distinct limitation: agents do not consistently adjust clarification to the cost of choosing incorrectly. These two capabilities are orthogonal. Repository search informs how confidently an assignment can be inferred from existing code, whereas consequence assessment determines whether acting on that inference without human confirmation is acceptable. A well-calibrated policy must integrate both—tolerating silent inference for low-impact, easily reversible conventions while requiring explicit confirmation for material contract, policy, or data-integrity decisions. Although the descriptive increase across ND severity tiers is suggestive, our results show no reliable risk-sensitive calibration in current models.

\paragraph{Implications for evaluation and human--agent workflows.}
End-to-end pass rates conflate acquiring a stakeholder decision with realizing it in code. Evaluating decision recovery, question targeting, and downstream realization separately pinpoints whether failures arise from discovery, elicitation, or implementation, and prevents lucky or precedent-aligned silent guesses from masquerading as sound uncertainty management. This decomposition also informs practical workflow design. Rather than forcing mandatory clarification on every minor ambiguity where aligned repository evidence supports efficient silent action, agents could maintain an explicit assumption ledger that records behaviorally consequential choices and the repository evidence used to resolve them. Because an agent cannot know a priori whether an existing codebase convention aligns with or conflicts with unstated user intent, human--agent workflows should allow clarification to be triggered dynamically as implementation uncovers new context, pairing silent execution on low-risk precedents with risk-sensitive confirmation gates whenever repository evidence is underdetermined or a precedent-backed assumption carries high consequence~\cite{amershi2019guidelines}.

\section{Threats to Validity}
\label{sec:threats}

\paragraph{Construct Validity.}
Decomposing tasks into stakeholder decisions and matching clarification questions involve subjective interpretation, which we mitigate by defining decisions through behaviorally distinct assignments, matching questions by whether their answers constrain those assignments, and validating both against human audits. Repository determinacy is likewise bounded by a finite inspection budget: annotators may miss indirect evidence or overinterpret local cues, so determinacy results remain relative to our protocol despite independent double annotation and oracle-blind adjudication. Finally, to prevent cross-stage bias in RQ3, an independent evaluator blinded to prior clarification behavior assesses downstream patch commitments.

\paragraph{Internal Validity.}
Our controlled protocol separates the decision to ask from the subsequent implementation phase, enabling us to isolate and precisely measure upfront clarification behavior. However, real-world coding workflows are often non-linear, involving interleaved cycles of exploration, implementation, and clarification. Consequently, our results characterize agents' clarification capabilities under a controlled, single-round setting, rather than fully capturing dynamic, interactive development processes. We identify the interaction between active execution and dynamically triggered clarification as a critical avenue for future work.

\paragraph{External Validity.}
The study examines three models in the \ifbAgentHarness{} harness on repository-level feature-implementation tasks. It is not clear whether the findings generalize to other models, codebases, or interactive environments.

\paragraph{Conclusion Validity.}
As noted in Section~\ref{sec:problem_formulation}, our evaluation characterizes observable clarification and implementation outcomes rather than the agent's internal reasoning. Statistically, although we use source- and decision-level bootstrap confidence intervals for paired and marginal comparisons, sample sizes become small in fine-grained strata—most notably ND/\ifbSOne{} ($n=3$ decisions) in RQ2 and unasked \textsc{Conflicting} observations ($n=12$ and $n=8$) in RQ3—which widens confidence intervals and limits statistical power for detecting interaction effects. Moreover, because clarification status in RQ3 is agent-selected rather than randomized, the gap between asked and unasked realization reflects an observational association rather than a controlled causal estimate.

\section{Conclusion}
\label{sec:conclusion}

As coding agents become autonomous repository-level developers, safely managing requirement underspecification remains a critical bottleneck. We introduced \ifbName{} to characterize the decision-level clarification boundary by separating whether an agent raises an unresolved stakeholder choice from what it implements after asking or remaining silent. Across three agents, clarification remains limited: facet visibility improves recovery, but persistent misses and poorly targeted questions reveal an ``illusion of completeness.'' Clarification is associated more strongly with repository determinacy than consequence severity, indicating sensitivity to missing evidence without reliable consequence-aware prioritization.

Downstream outcomes show why this boundary matters. Across \ifbModelDeepSeek{} and \ifbModelGLM{}, explicitly clarified decisions are realized correctly in 98.1\% and 94.2\% of cases, locating the key failure in decision acquisition rather than implementation once intent is known. Silence can be effective when repository evidence aligns with stakeholder intent, but becomes unreliable when evidence is absent or encodes a conflicting precedent. Evaluations should therefore separate decision acquisition from code realization, and future workflows should make repository-backed assumptions inspectable, support clarification throughout execution, and require stronger confirmation for consequential commitments.

\bibliographystyle{ACM-Reference-Format}
\bibliography{src/ref}

\end{document}
\endinput